# Voltage-Tunable Resonant Transport across $MoTe_2/WSe_2$ Heterostructure at Room Temperature

**Kajal Sharma[1 #], Abir Mukherjee[1 #], Manoj Kumar Kumawat[2], Rajendra Singh[2], Dhiman Mallick[3] and Samaresh Das[1*]**

[1] Centre for Applied Research in Electronics, Indian Institute of Technology Delhi, Delhi, 110016, India

[2] Department of Physics, Indian Institute of Technology Delhi, Delhi, 110016, India

[3] Department of Electrical Engineering, Indian Institute of Technology Delhi, Delhi, 110016, India

*** Corresponding Author: samareshdas@care.iitd.ac.in**

**#: Equal Contribution**

## Abstract

In this work, we investigate resonant tunneling in a TMDC-heterostructure integrating molecular beam epitaxy (MBE)-grown tri-layer $MoTe_2$ with chemical vapor deposition (CVD)-grown multilayer $WSe_2$. Electrical characterization reveals pronounced a significant performance exhibiting a peak current of ~2.4 nA and a peak-to-valley current ratio (PVR) of 1.5. Notably, electrostatic gate modulation enables up to 20% tuning of the resonant peak current, accompanied by a peak-voltage shift of ~180 mV. To elucidate the underlying transport mechanism, we develop a nonequilibrium quantum transport framework that correlates the electrostatic potential profile with quantum-mechanical transmission across the heterostructure, providing insights into the evolution of the tunneling characteristics under top-gate bias. Our analysis suggests that top-gate modulation alters the coupling between the 1D-quantized hole states in $MoTe_2$ and the 3D-hole states in $WSe_2$, thereby modifying the energy alignment and tunneling conditions. Consequently, different drain biases are required to access the resonant states, resulting in a shift in the operating point of the resonant tunneling diode (RTD). These findings establish gate-controlled modulation of resonant transport in 2D-heterostructures and highlight their potential for high frequency oscillators, neuromorphic computing and probabilistic computing elements (p-bits).

**Keywords:** Quantum Transport, MBE, CVD, Heterojunction Tunneling, Quantum Materials and NEGF.

# Introduction

2D Quantum materials have been attracting great interest for electronic and optoelectronic devices due to their excellent electrical, optical, and mechanical properties[1–4]. Of these, transition metal dichalcogenides (TMDCs) have been widely investigated owing to their tunable band gaps and strong light–matter interaction[5,6]. Stacking different 2D materials in van der Waals heterostructures enables control of the band alignment at their interfaces, thereby enhancing charge separation and carrier transport[7–10]. Therefore, these heterostructures have shown great promise for future electronic devices. $MoTe_2$ and $WSe_2$ are especially promising materials because of their complementary electronic properties and tunable band structure, which make them suitable for gate-controlled device applications[11–14]. Due to their distinctive transport phenomena, known as negative differential resistance (NDR), resonant tunnel diodes have been the subject of extensive research for many years, primarily in conventional semiconductor systems. A low-power, low-voltage negative differential conductance device can greatly benefit oscillators, novel memory, multi-state logic, and many other applications[15,16]. For many years, there has been a rapid advancement in the design optimization of resonant tunneling devices (RTD), primarily in III-V and II−VI heterostructures material systems[17–19]. However, obtaining a noticeable NDR at ambient temperature is extremely difficult in ordinary semiconducting materials due to inevitable interface roughness dispersion. The lack of out-of-plane dangling bonds at the interface in multilayer stacking of two-dimensional (2D) materials presents a fascinating alternative to conventional semiconductors and can enhance the interfacial imperfections that restrict the room-temperature NDR performance of the RTDs[20]. To achieve NDR in 2D heterostructure systems, a variety of graphene-based 2D material combinations are currently popular. However, combinations of various transition-metal dichalcogenides are currently receiving considerable attention because of their distinct behaviour when forming heterojunctions. It's interesting to note that semiconducting 2H-TMD materials typically exhibit a straight band gap in monolayer forms[21]. However, when two distinct pure TMD monolayers come together to form a heterostructure, their interlayer van der Waals (vdW) contact leads to novel electronic properties. In this work, we employ a $WSe_2$–$MoTe_2$ heterostructure as the resonant tunneling junction. We demonstrate hole transport through a highly crystalline trilayer $MoTe_2$ structure confined to a nanoscale area. The inter-medium tunneling current is effectively modulated by a transverse electric field controlled through the gate voltage. Our measurements provide evidence of hole tunneling between two different materials within the heterostructure.

Moreover, the ID-VDS characteristics show a gate-tuneable resonant peak, revealing the quantized energy states in the $MoTe_2$ quantum well at room temperature. The current of the resonant peak decreases systematically with the increase of the gate voltage with the shift of the position of the resonance along the drain-voltage axis. The gate-dependent changes are further resolved in the differential conductance ($dI/dV_{\mathrm{DS}}$) characteristics that provide a clear evidence of the gate-controlled evolution of the resonant states. Increasing the positive gate bias successively suppresses the resonant conductance pathway and leads to a transition to a more continuous transport regime. Our results show that a two-dimensional heterostructure has the potential to be used in quantum electronic devices operating at room temperature, as they exhibit gate-tunable resonant tunneling at room temperature.

# Experimental Section

The lateral $MoTe_2/WSe_2$ heterostructure was fabricated on the p-type Si (100) substrate with 300 nm $SiO_2$ layer. The substrate was initially cleaned thoroughly with piranha solution to remove organic and particulate pollutants. Sequential cleaning using acetone, isopropyl alcohol (IPA) and deionized water was then conducted. The wafer was cleaned and diced into pieces of roughly 1 cm by 1 cm and then the substrate was selected for the next stage of growth. First, a continuous $WSe_2$ layer was grown on the $SiO_2$ /Si substrate by chemical vapor deposition (CVD) under the optimal growth conditions described in our previous work[22]. Under optimal conditions, the substrate was fully covered with $WSe_2$. Subsequently, the structural and chemical quality of the as-grown $WSe_2$ layer was assessed by Raman spectroscopy and X-ray photoelectron spectroscopy (XPS) to confirm the formation of $WSe_2$ with the desired material quality. After CVD growth and characterization of $WSe_2$, the substrate was placed into the MBE system. The pre-annealing process was performed in the preparation chamber under ultrahigh-vacuum (UHV) conditions to minimize damage to the pre-existing $WSe_2$ layer during subsequent growth. The substrate was annealed for 3 hours at 150 °C with a ramp rate of 12 °C and a chamber pressure of about $4 \times 10^{-10}$ mbar to facilitate the removal of residual water and surface impurities. The substrate was transferred to the MBE growth chamber after pre-annealing, where the base pressure was maintained at approximately $2 \times 10^{-11}$ mbar[11].

Prior to deposition, the substrate temperature was raised to 470 °C and subsequently stabilized at 450 °C during the growth. Tellurium (Te) was supplied from a cracker cell, with the upper and lower cell temperatures maintained at 1000 °C and 325 °C, respectively, using ramp rates of 10 ºC and 5 ºC respectively. Molybdenum (Mo) was supplied using an electron-beam evaporation source operated at an emission current of 75 mA. To promote the formation of a layered $MoTe_2$ phase and suppress Te deficiency during growth, a Te: Mo flux ratio of approximately 11 was maintained. Before initiating Mo deposition, the Te shutter was opened to establish a Te-rich growth environment. The Mo shutter was subsequently opened to initiate the co-evaporation and growth of $MoTe_2$ on the $WSe_2$ surface. The relatively low growth rate was maintained to facilitate uniform and layered $MoTe_2$ growth. The growth was monitored in situ using reflection high-energy electron diffraction (RHEED) to examine the surface structure and reciprocal-lattice characteristics of the deposited film. The RHEED measurements were performed at an accelerating voltage of 12 kV and an emission current of 1.46 A. The evolution of the diffraction features was used to monitor the crystalline nature and layered growth of the $MoTe_2$ film, with particular attention to the formation of the desired 2H-$MoTe_2$ phase.

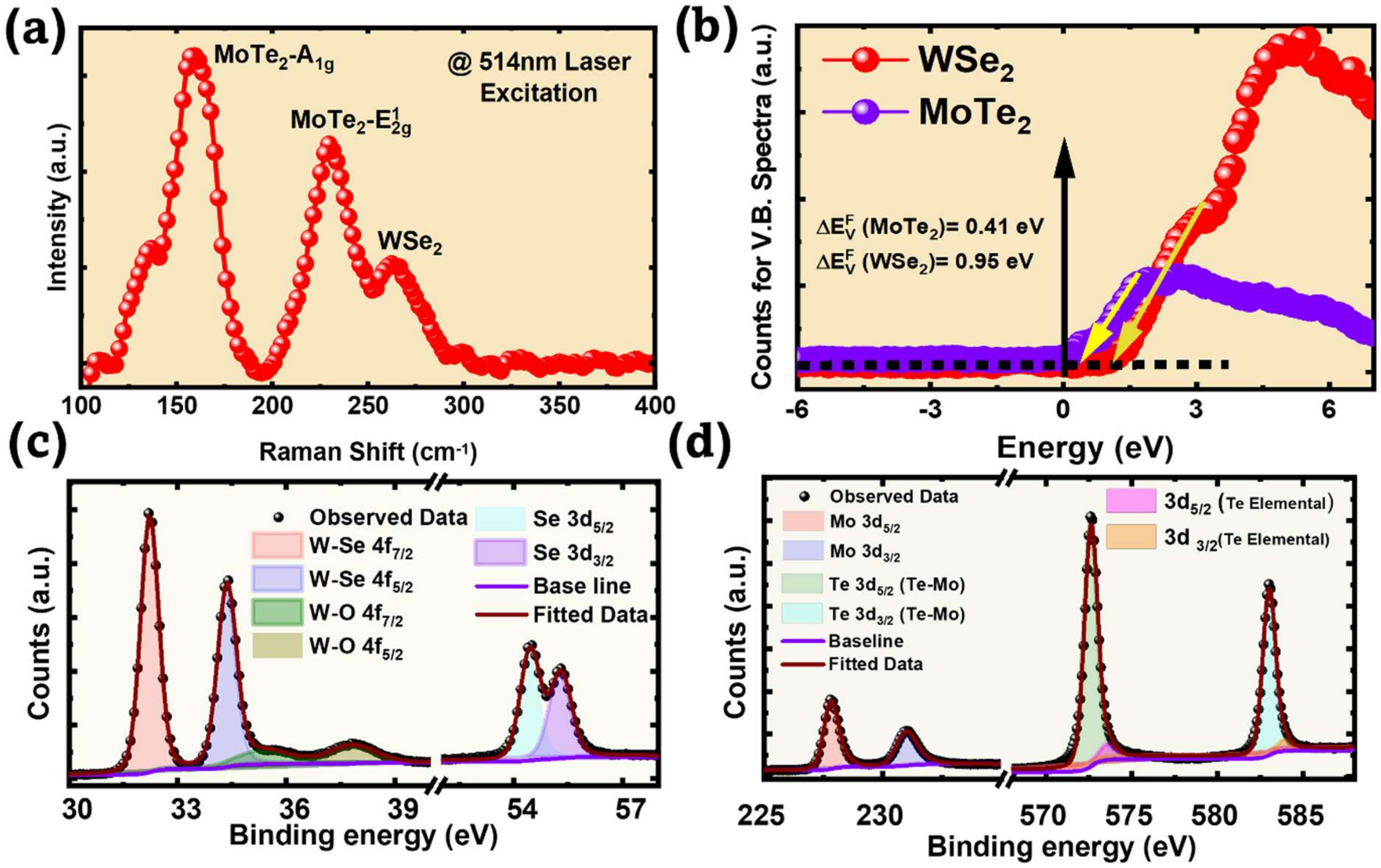

**FIG. 1 shows the structural and electronic characterization of the individual grown $WSe_2$ and $MoTe_2$ films. (a) Raman spectra of the heterostructure of $WSe_2$ and $MoTe_2$. (b) Valence-band spectra of $WSe_2$ and $MoTe_2$ (c) and (d) XPS spectra of $WSe_2$ and $MoTe_2$, respectively.**

Raman spectroscopy confirmed the successful growth of $MoTe_2/WSe_2$ heterostructure. The Raman spectrum shows characteristic peaks at ~ 158, 228 and 262 $cm^{-1}$[11,23]. The peaks at 158 and 228 $cm^{-1}$ correspond to the $A_{1g}$ and $E^1_{2g}$ vibrational modes of $MoTe_2$, respectively, and the peak at 262 $cm^{-1}$ is associated with the degenerate vibrational modes of $WSe_2$ in Figure 1(a). The presence of these characteristic Raman signatures confirms the successful fabrication of the $MoTe_2/WSe_2$ heterostructure. Figure 1(b) shows the valence-band spectra of the separately grown $WSe_2$ and $MoTe_2$. $WSe_2$ shows n-type behaviour, and $MoTe_2$ shows nearly intrinsic behaviour. Figures 1(c) and 1(d) show the respective XPS spectra of the separately grown $WSe_2$ and $MoTe_2$ films.

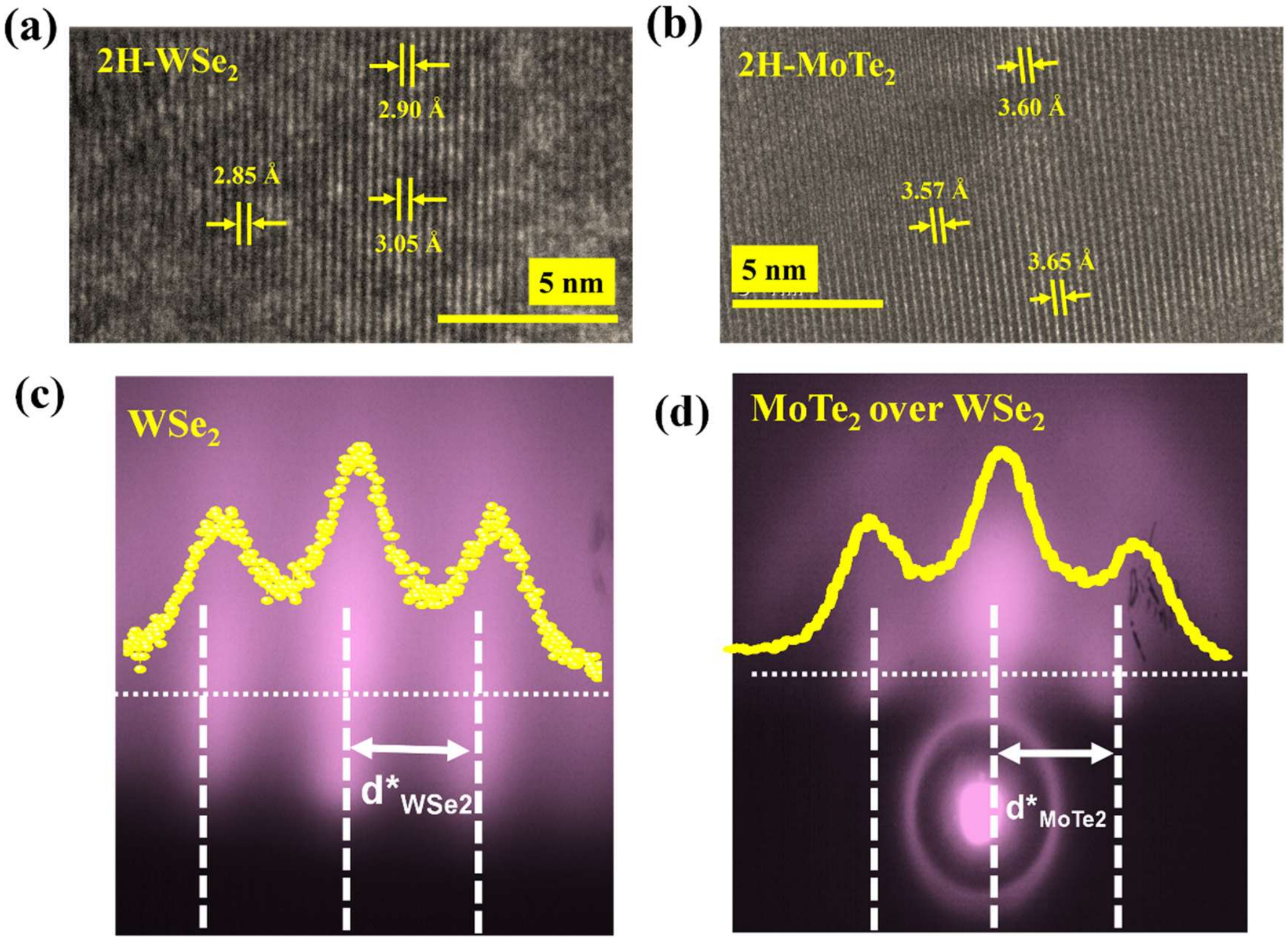

**FIG. 2 Characterization of crystallinity of grown $WSe_2$ and $MoTe_2$ films. (a) and (b) TEM images of $WSe_2$ and $MoTe_2$, respectively, showing crystalline domains with different grain sizes. (c) and (d) The corresponding RHEED patterns of $WSe_2$ and $MoTe_2$, respectively.**

The observed characteristic core-level peaks confirm the elemental composition and proper stoichiometry of both films. The stoichiometric properties and composition of the $MoTe_2/WSe_2$ heterostructure have been thoroughly characterized by X-ray photoelectron spectroscopy (XPS). Mo-$3d_{5/2}$ and $3d_{3/2}$ peaks were observed at 227.8 eV and 231.0 eV, while the deconvoluted Te $3d_{5/2}$ and $3d_{3/2}$ peaks appeared at 572.6 eV and 583.0 eV; these Mo and Te peak positions are associated with Mo-Te bonding[24]. A pair of peaks is also associated with elemental Te, which are positioned at 573.7 eV and 584.0 eV, W $4f_{7/2}$ and $4f_{5/2}$ peaks associated with W-Se bonding appeared at 32.25 eV and 34.4 eV, while another pair of tiny peaks appeared at 35.42 eV and 37.84 eV, which represent W-O bonding. Se $3d_{5/2}$ and $3d_{3/2}$ peaks were observed at 54.5 eV and 55.3 eV; these peaks are associated with Se bonding with W. The crystallinity of both films was evaluated by correlating the RHEED patterns with the corresponding TEM images, as shown in **Figure 2**. Figure 2(a) and (b) show the TEM images of $WSe_2$ and $MoTe_2$, respectively. The corresponding RHEED patterns are shown in Figure 2(c) and (d). In the case of $WSe_2$, the TEM image (Fig. 2(a)) shows crystalline domains with relatively small grain sizes. In contrast, $MoTe_2$ shows crystalline domains over larger grain sizes as can be seen in the TEM image (Figure 2 (b)).

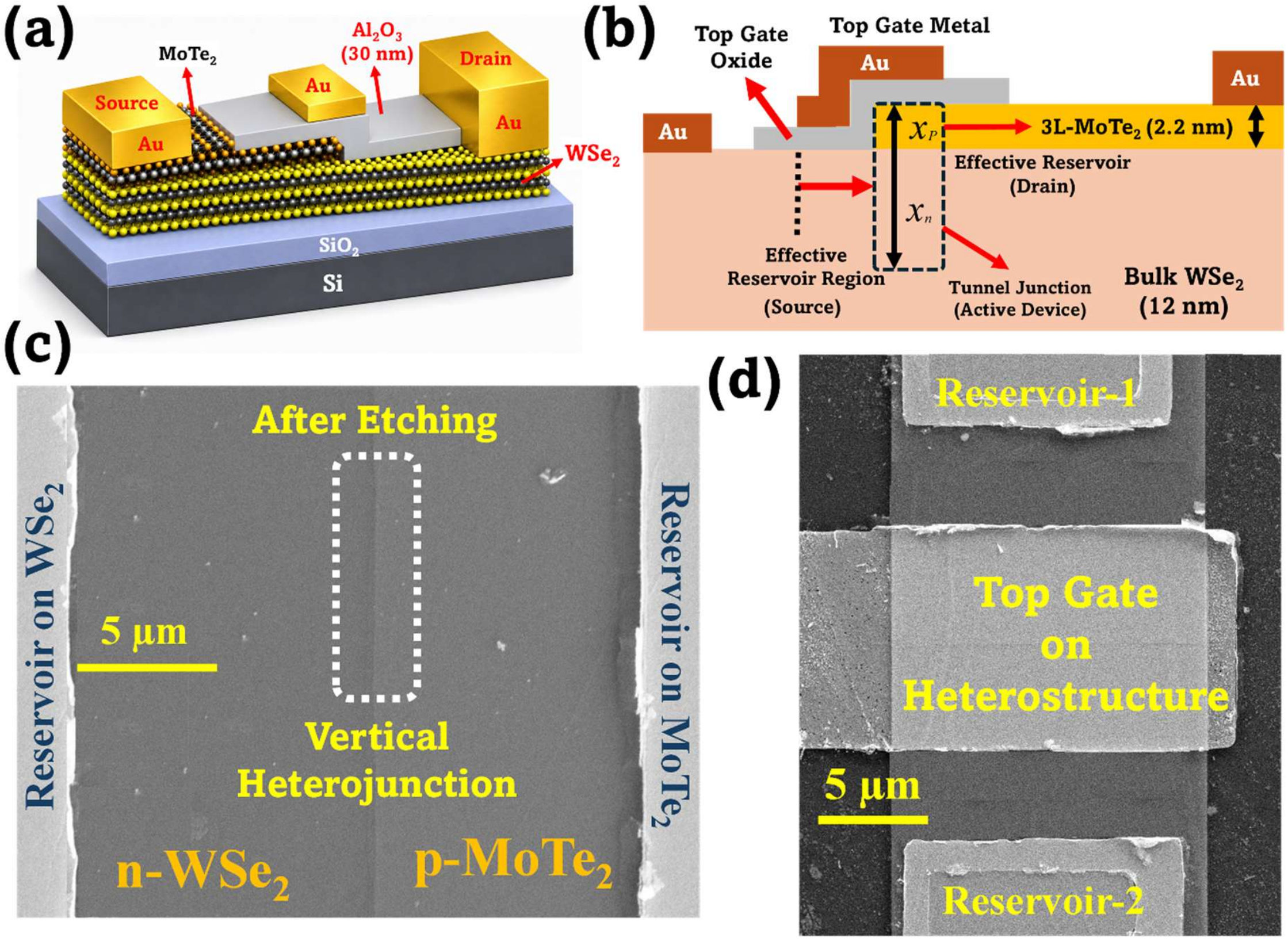

**FIG.3 shows (a) the schematic of the device, (b) the active device region with an effective source & drain (c, d) FESEM image of the fabricated device before and after gate patterning.**

This is consistent with the corresponding RHEED pattern (Figure 2(d)), which shows well-defined streaks, indicating a comparatively higher degree of long-range crystalline order and a predominantly crystalline nature of the $MoTe_2$ film. Following the growth of the $MoTe_2/WSe_2$ heterostructure, reactive ion etching (RIE) was employed to define and electrically isolate individual device mesas. The as grown heterostructure was patterned into isolated islands by etching through both the $MoTe_2$ and $WSe_2$ layers down to the underlying $SiO_2$ substrate. Later, several isolated heterostructure geometries for device fabrication were defined as shown in Figure 3. The RIE process was further optimized to achieve layer-by-layer etching of the MoTe2 film for controlled and selective removal of $MoTe_2$. A gas mixture of $SF_6$, $CHF_3$, $H_2$, $O_2$ and Ar with flow rates of 8, 5, 5, 3 and 5 sccm, respectively, with RF Power of 8 W for 12 secs was employed. These conditions were optimized based on our previously established layer-by-layer RIE process[22,25] to achieve controlled removal of $MoTe_2$ while minimizing damage to the underlying $WSe_2$ layer.

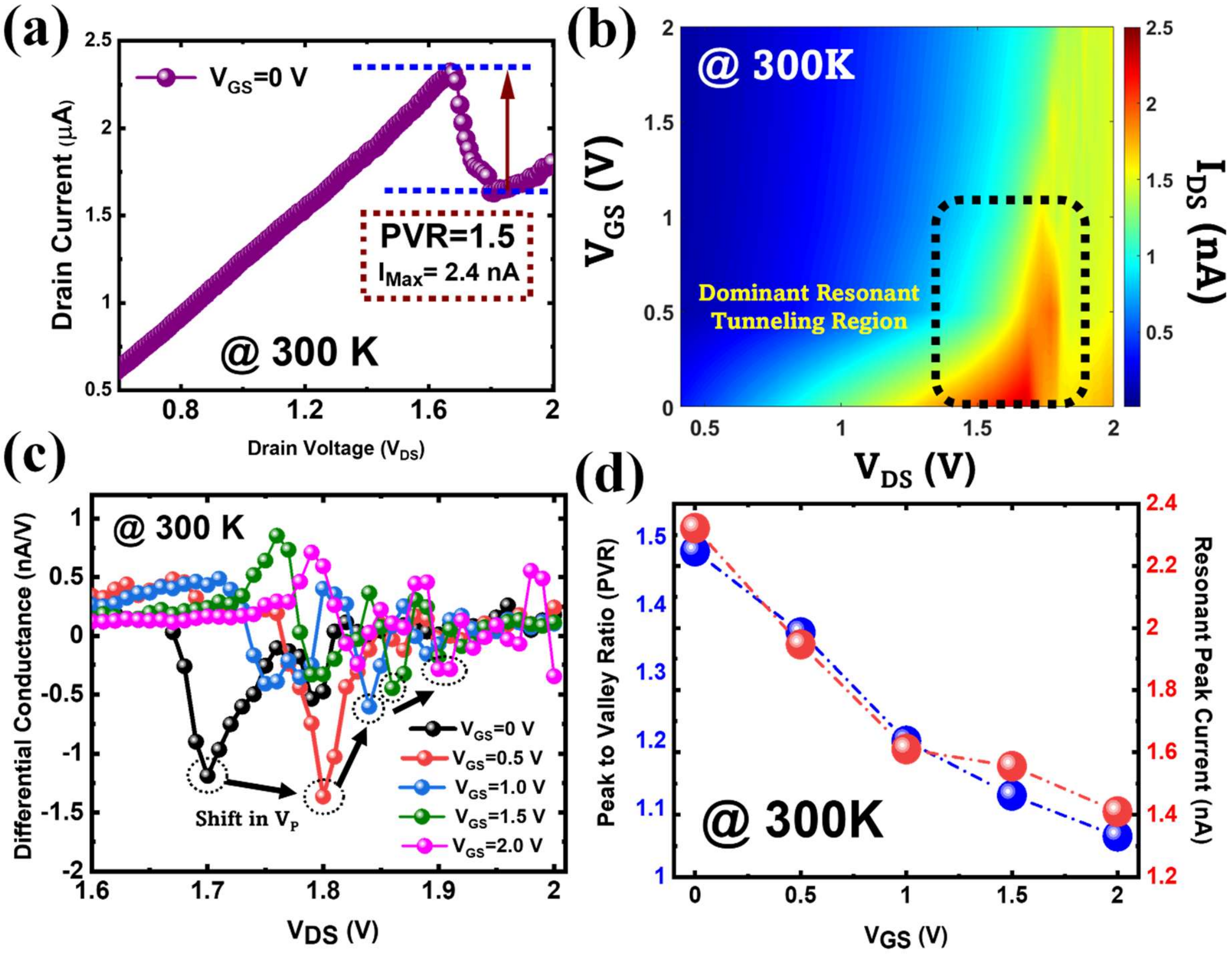

**FIG.4 demonstrates the resonant tunneling through the hetero-junction (a) without gate bias, (b) Contour map of $I_{DS}$, (c) differential conductance plot at different gate voltage and (d) variation in Maximum peak current and PVR with varying top gate voltages at room temperature.**

To form the lateral heterojunction, a second lithography step was performed to define and protect the desired heterointerface region. The exposed $MoTe_2$ was subsequently etched using the optimized RIE conditions. Now the second lithography step is performed to form source-drain contacts in the lateral heterojunction area, and Ti/Au is deposited via e-beam evaporation to ensure accurate liftoff. A 30 nm $Al_2O_3$ layer was deposited via ALD (Atomic Layer Deposition) for the gate oxide, and then Ti/Au (20:60nm) was deposited on the top of the device for top gate formation for gate-dependent tunneling transport measurements shown in the schematic in **Figure 3**. Electrical characterization of the fabricated device was carried out under i-situ condition (@ $10^{-6}$ mbar vacuum) inside Lakeshore Cryotronic-336 probe station. Three

SMUs were connected with Keithley 4200A-SCS parameter analyzer for transport measurements. First, two SMUs were calibrated properly to measure in-plane transport features between the hetero-structure, the third one was introduced, followed by pre-calibration to introduce the gate control. Under zero gate bias, the resonant transport characteristics appeared with a maximum peak current of ~ 2.4 nA with PVR 1.5 (see **FIG.4 (a)**). With increasing gate voltages towards 2V, the conductance path shrinks down, thereby reducing the tunneling peak current in **Fig.4(b)**. Furthermore, it is interesting to note that the resonant peak location shifts towards high drain voltages as the gate voltage increases. It is also noteworthy that increasing positive gate voltages directly reduce both the PVR (from 1.5 to 1.08) and the maximum peak current (from 2.4 nA to 1.4 nA), as depicted in Fig. **4(d).** To explore the fundamental background physics behind the transport through the heterojunction, a second-quantized field operator-based Hamiltonian needs to be constructed. The total Hamiltonian of the system, including the impacts approaching from reservoirs, phonons, and the electrostatic control due to the top gate, can be written as follows[11,26–28]:

$$
\begin{aligned}
H &= \sum_{i} H_{ISO}^{C} c_i^{+} c_i + \sum_{j} H_{ISO}^{V} v_j^{+} v_j + \sum_{\gamma} \left( \hbar\omega_{\gamma} + \tfrac{1}{2} \right) b_{\gamma}^{+} b_{\gamma} + \sum_{R} H_{ISO}^{G} d_k^{+} d_k \\
&+ \sum_{i,j,\beta} \left( \tau_{ij}^{\gamma} v_i^{+} v_j b_{\gamma} + \tau_{ij}^{\gamma} {*} v_i^{+} v_j b_{\gamma}^{+} + \tau_{ji}^{\gamma} c_j^{+} c_i b_{\gamma} + \tau_{ij}^{\gamma} {*} c_j^{+} c_i b_{\gamma}^{+} \right) \\
&+ \sum_{i,r} \left( \tau_{ir} c_i^{+} c_r + \tau_{ri} {*} c_r^{+} c_i \right) + \sum_{i,r} \left( \tau_{ir} v_i^{+} v_r + \tau_{ri} {*} v_r^{+} v_i \right)
\end{aligned}
\tag{1}
$$

To evaluate the equilibrium $E_C$ and $E_V$ profile (i.e. the band bending) along the device (before Schrödinger-Poisson consistency), experimentally calculated parameters (from UPS, UVIS, and KPFM) are used to determine the $N_D$ and $N_V$ as follows:

$$
\begin{aligned}
\Delta E^{MoTe_2}(y) &= \Delta E^{MoTe_2}(0) - \frac{q^2 N_A}{2\varepsilon_S} \left( y + y_p \right)^2 \\
\Delta E^{WSe_2}(y) &= \Delta E^{WSe_2}(0) + \frac{q^2 N_D}{2\varepsilon_S} \left( y_n - y \right)^2
\end{aligned}
\tag{2}
$$

$\left| \Delta E^{MoTe_2}(0) - \Delta E^{WSe_2}(0) \right|$ corresponds to the band-offsets exactly at the junction. To visualize the effective source/drain, it is noteworthy to mention that the active device,

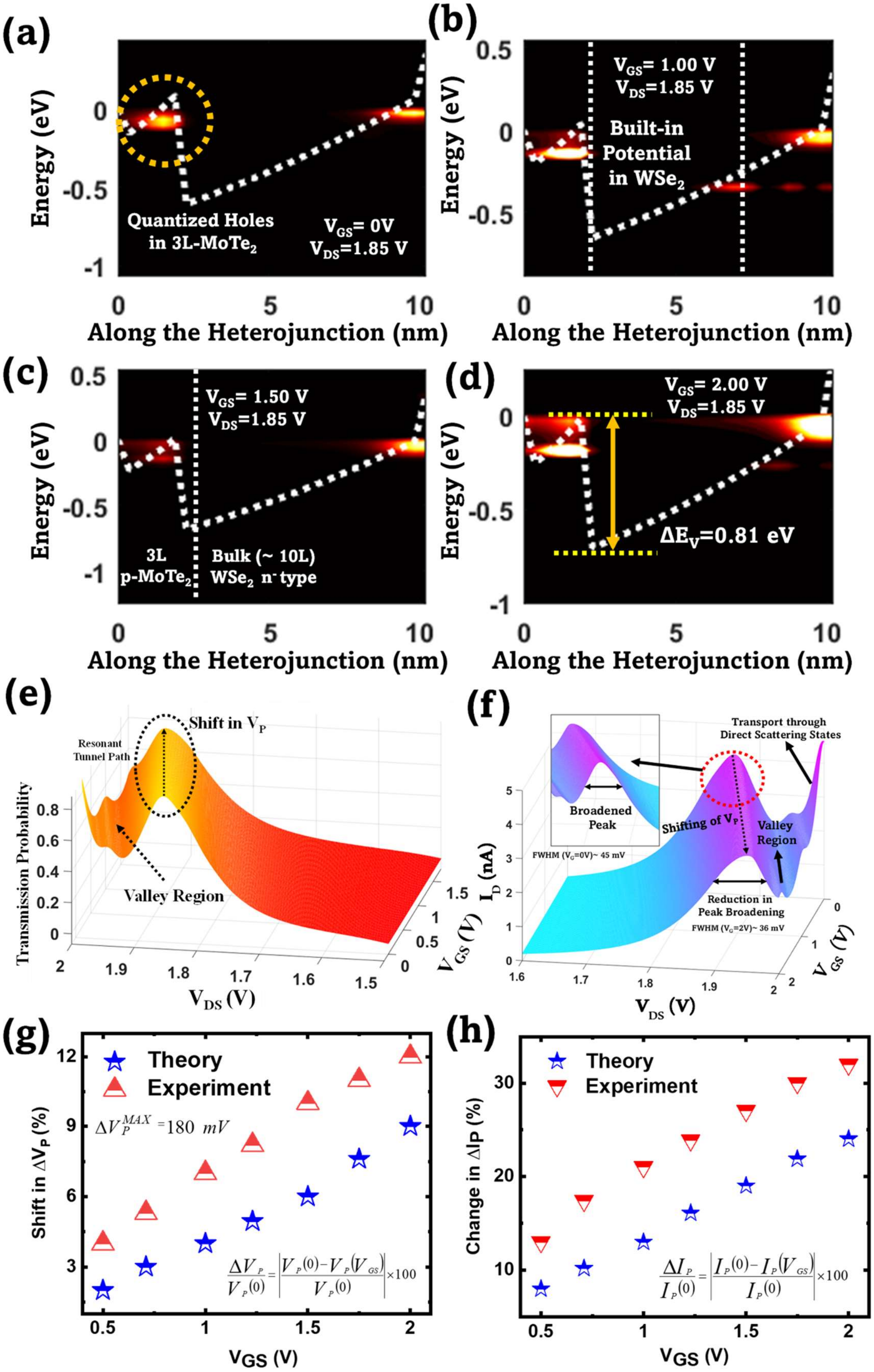

**FIG.5 (a-d) LDOS with varying $V_{GS}$ with fixed $V_{DS}$, (e, f) the contour mapping of tunneling probability and $I_D$ with varying $V_{GS}$ and $V_{DS}$ at 300K, (g, h) Shift in $V_P$ and $I_P$ due to gate voltage.**

responsible for carrier quantization, is the interface including the spatial extend due to the built-in non-linear potential at both sides, where remaining part of both the materials can be considered as source/drain reservoirs even if it is beneath the top-gate, equivalent to the understanding of accumulation gates[29,30].

$$\overline{\overline{\Sigma}}^{In}_{s/d}(E) = b_{\text{int}} \left\{ [\tau]^{+} \left[ n_{s/d}(E) \right] [\tau] \right\} = b_{\text{int}} \left\{ [\tau]^{+} \left[ A_{s/d}(E) f_{s/d}(E,T) \right] [\tau] \right\} \tag{3}$$

As shown in FIG. 3, quantized holes at the junction are primarily responsible for this transport. Therefore, **equ.(1)** can be reduced to,

$$\begin{aligned} H = & \sum_{j} H^{V}_{ISO} v_j^{+} v_j + \sum_{\gamma} \left( \hbar\omega_{\gamma} + {}^{1}\!/_{2} \right) b_{\gamma}^{+} b_{\gamma} + \sum_{R} H^{G}_{ISO} v_k^{+} v_k \\ & + \sum_{i,j,\beta} \left( \tau_{ij}^{\gamma} v_i^{+} v_j b_{\gamma} + \tau_{ij}^{\gamma} {}^{*} v_i^{+} v_j b_{\gamma}^{+} \right) + \sum_{i,r} \left( \tau_{ir} v_i^{+} v_r + \tau_{ri} {}^{*} v_r^{+} v_i \right) \end{aligned}$$

The Green’s function representing the transport of a single particle in quantum field theory is given by, replacing the basis state vectors with field operators as,

$$\Theta\left(\vec{r}_2,t_2;\vec{r}_1,t_1\right) = -i\left\langle T\left[ \phi\left(\vec{r}_2,t_2\right) \phi^{+}\left(\vec{r}_1,t_1\right) \right] \right\rangle \tag{4-a}$$

T being the Wick time-ordering operator that rearranges the field operators, placing the function of a later time to the left (indicating later operation) with respect to the function of a former time, preserving the symmetry/anti-symmetry property of the particles. while the total number of particles at time t is given by[11,26,27]:

$$N(t) = \left\langle 0 \left| \phi^{+}\left(\vec{r},t\right) \phi\left(\vec{r},t\right) \right| 0 \right\rangle = \left\langle \phi^{+}\left(\vec{r},t\right) \phi\left(\vec{r},t\right) \right\rangle \tag{4-b}$$

The local transmission coefficient can be considered as the product of the local spectral density at any point within the channel due to the source,

$$A_l^S\left(E,y_m\right) = \left[ \left[ \Theta_{Ch}\left(E,y_m\right) \right] \left[ \Pi^{S}(E,y_1) \right] \left[ \Theta_{Ch}\left(E,y_m\right) \right]^{+} \right]_{ll} \tag{5-a}$$

and the level broadening due to carrier escape to the drain: $\left[\Pi^{D}(E,y_n)\right]$.

The net transmission coefficient ($T_{S \rightarrow D}$) for the transport of the charges between source and drain can be obtained to be[31],

$$T_{S \rightarrow D}(E) = Tr\left(\left[A_l^{S}(E,y_m)\right]\left[\Pi^{D}(E,y_n)\right]\right) = Tr\left(\left[\Pi^{S}(E,y_1)\right]\left[A_l^{D}(E,y_m)\right]\right) \quad \text{(5-b)}$$

Thus, the current expression can be found to be[32,33],

$$I_{DS} = \left(\frac{e}{2\pi\hbar}\right) \int_{-\Delta}^{+\Delta} dE \sum_{m=1}^{2} Tr\left\{ \left(\mathrm{M}_{Out}(E)\right) - \left(\mathrm{M}_{In}(E)\right) \right\} \quad \text{(6)}$$

Hence, the current expression can be found to be[26,31,34]:

$$I_{DS} = \left(\frac{e}{2\pi\hbar}\right) \int_{-\Delta}^{+\Delta} dE \; Tr\left\{ \Pi_{ii'}^{S}(E)\Theta_{i'j}^{M}(E)\Pi_{jj'}^{D}(E)\Theta_{j's}^{+M}(E) \right\} \Delta f(\mu_{sd}) \quad \text{(7)}$$

Since $WSe_2$ is $n^{-}$ type doped, holes do not contribute significantly to transport within $WSe_2$. Instead, the quantized hole states in p-type $MoTe_2$ tunnel into $WSe_2$, occupying its available empty states, as corroborated by the theoretically calculated LDOS shown in **Fig. 5(a–d)**. Applying a positive gate voltage enhances the effective tunneling barrier, leading to a shift in the peak position, a reduced peak-to-valley ratio (PVR), and a narrower resonance peak (see **Fig.5(e, f)**). The shift in the peak voltage ($V_P$) indicates that the quantized hole energy level(s) move to higher energies, requiring a relatively higher drain–source bias $V_{DS}$ to access the corresponding resonant states, as consistent with the experimental results. **Fig. 5(g, h**) depicts the control of the gate voltage over the tunnel junction in terms of the percentage shift/change in $V_P$ and $I_P$, along with the theoretically predicted and experimentally measured data. The dissimilarities between theory and experimental results may arise from variations in gate coupling in the active device, as well as from over-effective source/drain and from deviations from a nearly ideal tunnel-junction formation. However, variation of doping (locally) can also cause a significant impact on device performance.

## Conclusion

In this article, we propose a hybrid-growth approach to achieve gate-tunable resonant tunneling by combining MBE-grown $MoTe_2$ with a CVD-grown multilayer $WSe_2$ reservoir. The main novelty is the electrical control of resonant transport in this heterostructure. The application of gate bias results in a suppression of the tunneling peak current and a shift of the resonance toward higher drain voltages, achieving a peak current of ~2.4 nA and a peak-to-valley current ratio of 1.5. Gate-induced reallocation of the resonant current peak has applications in quantum oscillators, THz sources, multi-valued logic, and memory Cells. The variation in peak voltage ($V_P$) provides a way to dynamically tune the operating point of the RTD, whereas the percentage variation in peak current ($I_P$) provides an effective means of controlling the oscillation frequency and speed-related parameters. The tunable $V_P$ can be used to adjust the threshold voltage for neuron firing in neuromorphic circuits, thereby offering additional degrees of freedom to mimic biological neuron dynamics. This work connects device-level electrostatic modulation to quantum-mechanical transport via non-equilibrium transport theory, paving the way for understanding and engineering bias-dependent resonances in 2D heterostructures. In addition to demonstrating voltage-tunable tunneling, our work shows the potential of combining complementary growth techniques to integrate different 2D materials into quantum transport architectures, opening a new prospect for electrically reconfigurable quantum electronic devices.

## ACKNOWLEDGMENTS

The authors acknowledge the Anusandhan National Research Foundation (ANRF), India, for financial support and infrastructural advancement through Grant No. SPR/2023/000314. They also acknowledge funding support from the National Quantum Mission (NQM), an initiative of the Department of Science and Technology (DST), Government of India. The authors extend their gratitude to the Ministry of Human Resource Development (MHRD), India, for funding this work through the “Grand Challenge Project on MBE Growth of 2D Materials” (Grant No. MI01800G). The authors are grateful to the Central Research Facility (CRF), Sophisticated Analytical and Technical Help Institutes (SATHI), and Nanoscale Research Facility (NRF), IIT Delhi, for infrastructural support. The authors thank Dr. Atul Kumar Singh, CRF, IIT Delhi, Dr. Kamlesh Bhatt, Dept. of Physics, IIT Delhi and Mr. Akash Kumar Sahu, CARE, IIT Delhi for having fruitful discussions.

## Conflict of Interest

The authors have no conflicts to disclose.

## Authors’ Contribution

**#: K.S. and A.M. contributed equally to this work.**

All authors contributed to data analysis and discussion of the results. All authors reviewed and contributed to the final version of the manuscript.